\documentclass[article]{aa}  

\usepackage{graphicx}
\usepackage{tikz}

\usepackage{txfonts}
\usepackage{units}
\usepackage{soul}
\setstcolor{red}
\usepackage{keyval}
\usepackage{natbib}
\usepackage{hyperref} 
\usepackage{xcolor}
\usepackage{xspace}
\usepackage{placeins}
\usepackage{booktabs}
\usepackage[capitalize]{cleveref}
\crefformat{section}{Sect. #2#1#3}

\definecolor{lime}{HTML}{A6CE39}

\hypersetup{
    pdftitle={M2F_3C120},
    pdfauthor={Sergio Dzib},
    colorlinks=false,      
    linkcolor=purple,
    filecolor=magenta,      
    urlcolor=violet,
    citecolor=teal,  
}
\newcommand{\ttar}{3C\,120\xspace}

\usepackage{txfonts}

\titlerunning{VLBA+EF and GMVA polarimetric observation of 3C\,120} 
\authorrunning{Dzib et al.}
\begin{document}

\title{Polarimetric VLBI constraints on the magnetic field in the inner jet of the Seyfert galaxy 3C\,120}

   \author{Sergio A. Dzib\inst{1} \and Jack D. Livingston\inst{1} \and Aleksei S. Nikonov\inst{1} %
   \and Georgios F. Paraschos\inst{2,3,1}  
  \and Anne Baczko\inst{4,1} \and Mikhail~M.~Lisakov\inst{5}  \and Andrei P. Lobanov\inst{1} \and Eduardo Ros\inst{1} \and J. Anton Zensus\inst{1}
   \and Vieri Bartolini\inst{1} \and Petra Benke\inst{6,1} \and Lena~C.~Debbrecht\inst{1} \and Jong-Seo~Kim\inst{1} \and Joana~A.~Kramer\inst{7,1} \and Nicholas MacDonald\inst{8,1} \and Saurabh\inst{1} \and Maciek Wielgus\inst{9}  \and Guang-Yao~Zhao\inst{1}
\and Jan~Wagner \inst{1}
   \and Iv\'an~Agudo\inst{9} \and Ioannis Myserlis\inst{10,1}  
           }
   \institute{\inst{1}{ Max Planck Institute f\"ur Radioastronomie, Auf dem Hügel 69, D-53121 Bonn}\\              
\inst{2}{ Finnish Centre for Astronomy with ESO, University of Turku, FI-20014 Turku, Finland}\\
\inst{3}{ Aalto University Metsähovi Radio Observatory, Metsähovintie 114, FI-02540 Kylmälä, Finland}\\
\inst{4}{ Department of Space, Earth and Environment, Chalmers University of Technology, SE-41296 Gothenburg, Sweden}\\
\inst{5}{ Instituto de F\'{i}sica, Pontificia Universidad Cat\'{o}lica de Valpara\'{i}so, Casilla 4059, Valpara\'{i}so, Chile}\\
\inst{6}{ Helmholtz-Zentrum für Geoforschung, Telegrafenberg, D-14473, Potsdam, Germany}\\
\inst{7}{ Anton Pannekoek Institute for Astronomy, University of Amsterdam, Science Park 904, NL-1098 XH, Amsterdam, The Netherlands}\\
\inst{8}{ Department of Physics and Astronomy, University of Mississippi, University, Mississippi 38677, USA}\\
\inst{9}{ Instituto de Astrofísica de Andalucía-CSIC, Glorieta de la Astronomía s/n, E-18008 Granada, Spain}\\
\inst{10}{ Institut de Radioastronomie Millimétrique, Avenida Divina Pastora, 7, Local 20, E-18012 Granada, Spain}
}

   \date{Received XX; accepted YY}

\abstract
{We present quasi-simultaneous multi-frequency very long baseline interferometry (VLBI) polarimetric observations of the inner jet of the radio-loud active galactic nucleus 3C\,120, obtained with the Very Long Baseline Array and Effelsberg at 12, 15, 24, and 43\,GHz, and with the global millimeter VLBI array at 86\,GHz. After carefully aligning the images using optically thin jet features, we measure the frequency-dependent shift of the apparent jet origin (VLBI core) and find that the core position follows a power-law relation $r_{\mathrm{core}} \propto \nu^{-1/k_r}$ with $k_r = 0.94 \pm 0.16$, consistent with a conical, synchrotron self-absorbed jet close to equipartition. From the core-shift measurements, we infer a magnetic field strength of $B_{\rm 1pc} \sim 0.17-0.25$\,G at a projected distance of 1\,pc from the jet apex. Using the aligned five-frequency data set, we perform a spatially resolved synchrotron self-absorption analysis and derive longitudinal profiles of the turnover frequency, turnover intensity, and magnetic-field strength along the jet. 
The magnetic field exhibits an overall power-law decline with distance, with evidence for a change in slope within the innermost milliarcsecond, although the statitical evidence is inconclusive. In this model, downstream of the break, the field decreases as $B \propto r^{-0.6\pm0.5}$, consistent with the canonical $B \propto r^{-1}$ scaling expected for a predominantly toroidal magnetic field. Upstream of this region, the decline steepens to $B \propto r^{-2.5\pm0.3}$, suggesting that the inner profile reflects local conditions in the jet rather than the global magnetic-field structure. In addition, we analyze the linear polarization, Faraday rotation, intrinsic electric vector position angles, and depolarization properties of the source, revealing a complex magneto-ionic environment in the inner jet. Higher-frequency VLBI observations will be essential for probing smaller scales and determining wheter and where the magnetic-field profile transitions to the canonical jet scaling closer to the central engine.}


   \maketitle

\section{Introduction} 

\begin{table*}[!th]
    \begin{center}
    \small
    \setlength{\tabcolsep}{0.65em}
    \renewcommand{\arraystretch}{1.2}
    \caption{Observed bands, values used throughout the data calibration, and peak Stokes I and linear polarization intensities. }\label{tab:calib}
    \begin{tabular}{cccccccccccccc}
    \hline\hline
    Band   & $\nu_c$& Range & $b_{\mathrm{maj}}$ & $b_{\mathrm{min}}$ & $b_{\mathrm{PA}}$ &$G_c$  & $\sigma_{\rm dterms}$ & EVPA$_{\rm VLA}$ & $\sigma_{\rm EVPA}$  & Peak I  & $\sigma_{\rm I}$ & Peak P & $\sigma_{\rm P}$ \\
    name   & [GHz] & [GHz]  &  [mas]  & [mas] & [$^{\circ}$] &    &       & [$^{\circ}$]  & [$^{\circ}$]  &  [$\mathrm{\frac{mJy}{beam}}$] &    [$\mathrm{\frac{mJy}{beam}}$]   &   [$\mathrm{\frac{mJy}{beam}}$]     & [$\mathrm{\frac{mJy}{beam}}$]   \\
    (1)   & (2) & (3)  & (4) & (5) & (6) &(7)      &   (8)    & (9)  & (10)  & (11)      &   (12)    & (13)  & (14)  \\
    \hline
    12\,GHz & $12.168$ & $11.912 - 12.424$  & $1.60$ & $0.43$   & $-9.2$ & $1.03$ & $0.031$ & $-28.64$ & $3.38$ & $368.1$ & $0.7$ & 14 & 2 \\
    15\,GHz & $15.368$ & $15.112 - 15.624$  & $0.92$ & $0.40$ & $-3.2$ & $1.09$ & $0.021$ & $-36.07$ & $1.15$  & $789$ & $6$ & 16 & 2 \\
    24\,GHz & $23.568$ & $23.312 - 23.824$  & $0.85$ & $0.34$ & $-10.4$ & $1.25$ & $0.031$ & $-40.63$ & $1.19$  & $1128$ & $3$ & 22 & 2   \\
    43\,GHz & $43.169$ & $42.913 - 43.425$  & $0.35$ & $0.14$ & $-7.0$ & $1.60$ & $0.016$ & $-42.02$ & $1.73$ & $1339$ & $2$ & 19 & 2\\
    86\,GHz & $86.265$ & $86.107 - 86.427$  & $0.26$ & $0.05$ & $-7.5$ & - & $0.041$ &  $-25.70^{*}$ & $2.1^{*}$   & $1039.6$ & $0.9$ & 15 & 2 \\
    \hline
    \end{tabular}
 \end{center}
 \footnotesize
    \tablefoot{ The VLBA  (12 -- 43 GHz) and GMVA (86 GHz) observations were carried out on 1 and 8 October 2022, respectively.\\
    Columns descriptions: (1) the band name used in the text, (2) the observed central frequency, (3) range of observed frequencies, (4-6) the major and minor axis, and the position angle of the restoring beam at each frequency, (7) the gain corrections discussed in \protect\cref{sec:apriori}, (8) scatter of D-terms, (9) absolute EVPA correction from VLA observations at $\nu_c$;  for the 86\,GHz band, denoted by stars, the \texttt{\href{https://polami.iaa.es/}{POLAMI}} (\href{https://polami.iaa.es/}{https://polami.iaa.es/}) data were used \citep{agudo2018}, (10) scatter of the model of EVPA, (11) the peak Stokes I, (12) the noise in Stokes I based on the rms of the map, (13) the peak linear polarization, and (14) the median noise in linear polarization calculated using the method outlined in~\cref{sec:pol}.}
\end{table*}

The central regions of most galaxies host supermassive black holes (SMBHs), many of which continue to grow by vigorously accreting material from their surroundings. These Active Galactic Nuclei (AGN) are excellent laboratories for studying relativistic high-energy processes and the relationship between accretion and jet properties.  Magnetic fields play a significant role in these processes \citep[e.g.,][]{gabuzda2017b}. They can be studied through polarized emission; however, this is observationally challenging because the polarized signal is significantly weaker than the total intensity and affected by propagation effects such as Faraday rotation and depolarization \citep[e.g.,][]{homan2005,park2022}. As a result, direct observational constraints on magnetic-field structures and strengths near the jet base remain difficult to obtain.

Polarimetric imaging with very long baseline interferometry (VLBI) provides the angular resolution required to isolate the innermost jet regions and to map linear polarization on parsec and sub-parsec scales \citep{Leppanen1995,Gomez2016,Gabuzda2015,Gabuzda2017}. VLBI observations at multiple frequencies also enable studies of synchrotron opacity effects, such as the frequency-dependent shift of the VLBI core, Faraday rotation, and the spectral turnover associated with synchrotron self-absorption \citep[e.g., ][]{Paraschos2024}. The combination of polarimetric and opacity measurements provides robust constraints on the strength and structure of magnetic fields in AGN jets down to the finest angular and linear scales \citep[e.g.,][]{bartolini2025}.

This combination is employed in the project M2FINDERS (Mapping Magnetic Fields with Interferometry down to Event Horizon Scales) for probing the magnetic fields in a sample of AGN jets on linear scales smaller than 10,000 gravitational radii \citep{zensus2024}. In this context, the nearby radio-loud AGN \ttar represents an excellent target. At a redshift of $z=0.033$ \citep{burbidge1967}, it hosts an SMBH with a mass of $5.6\times10^7\,\mathrm{M_\odot}$ \citep{bentz2015} and is classified as a Seyfert~1 galaxy and a broad-line radio galaxy \citep{walker1987}. Its one-sided jet, inclined at $\sim9.7^\circ$ to the line of sight \citep{Hovatta2009}, exhibits apparent superluminal motion \citep{zensus1988} and extends to projected scales of $\sim100$\,kpc \citep{walker1987}.

Previous VLBI studies of \ttar have revealed a complex inner-jet structure and significant Faraday rotation. In particular, \citet{Gomez2011} analyzed multi-epoch, multi-frequency Very Long Baseline Array (VLBA) observations obtained primarily between 2000 and 2001, supplemented by additional VLBA epochs, and reported a stationary feature with a large, persistent rotation measure. They attributed this feature to either a sheath of thermal electrons surrounding the jet or to localized foreground Faraday-rotating material. While these studies provided valuable insights into the polarization and Faraday properties of the source, they did not attempt a combined analysis of synchrotron opacity effects and magnetic-field strength based on core-shift or spectral turnover measurements.

In this work, we present new high-resolution multi-frequency VLBI observations of \ttar obtained with the VLBA and the global millimeter VLBI array \citep[GMVA; ][]{boccardi2017,ros2024}, covering frequencies from 12\,GHz to 86\,GHz. We analyze the structure of the innermost jet region, as well as measurements of polarization and magnetic fields. Following \citet{Gomez2011}, we adopt a luminosity distance of $D_{\rm L}=140$\,Mpc for \ttar ($z=0.033$), corresponding to a projected linear scale of $0.64$\,pc\,mas$^{-1}$.

\section{Observations} 
VLBI observations of 3C\,120 were carried out as part of the M2FINDERS project. First, the target source was observed on October~1, 2022, using the VLBA and the Effelsberg 100-m Radio Telescope (EF) as a joint VLBI network (named VLBA+EF through the paper) under the project code BL298. The central observed frequencies are 12.168, 15.368, 23.568, and 43.169\,GHz. These VLBA+EF observations also included the sources NRAO\,150, 3C\,111, and NGC\,1052. Eight of the ten VLBA antennas were available for these observations, with Pie Town and North Liberty missing. Second, \ttar was observed with the GMVA under the project code MB019A on October~8, 2022, at 86.265\,GHz. 

\subsection{Data reduction}
\label{sec:apriori}
For the VLBA+EF observations, the a priori amplitude and phase calibration was performed using AIPS, followed by amplitude and phase self-calibration. The calibration procedure is described in detail by \citet{Livingston2025}. During calibration, a systematic loss of flux density was identified, caused by a mismatch between the VLBA and Effelsberg frequency setups during correlation. To correct for this effect, the VLBI flux densities were compared with quasi-simultaneous VLA observations of NRAO~150 obtained on October 10, 2022. The resulting multiplicative gain correction factors, $G_c$, are listed in column 7 of Table~\ref{tab:calib}.

Polarization leakage (D-term) calibration was performed using GPCAL \citep{Park2021}, with NRAO~150, 3C~111, and 3C~120 as calibrators. The absolute EVPA calibration was obtained by comparing the VLBI polarization measurements of NRAO~150 with the VLA observations, as described by \citet{Livingston2025}.

The a priori calibration for the GMVA observation was performed using the \texttt{rPicard/CASA v7.8.1}\footnote{\href{https://bitbucket.org/M_Janssen/picard/src/master/}{https://bitbucket.org/M\_Janssen/picard/src/master/}} pipeline \citep{Janssen2019}. The overall gain and absolute EVPA corrections are shown in \cref{tab:calib}. The polarization leakage calibration of the GMVA data was done using \texttt{GPCAL}\footnote{\href{https://github.com/jhparkastro/gpcal}{https://github.com/jhparkastro/gpcal}} \citep{Park2021}, using the radio sources 0420$-$014 and OJ\,287 as calibrators and applying ten iterations of self-calibration. 

\subsection{Imaging and error estimation} 
\label{sec:pol}

\begin{figure}
    \centering
   \includegraphics[width=0.99\columnwidth, height=0.91\textheight, keepaspectratio=false]{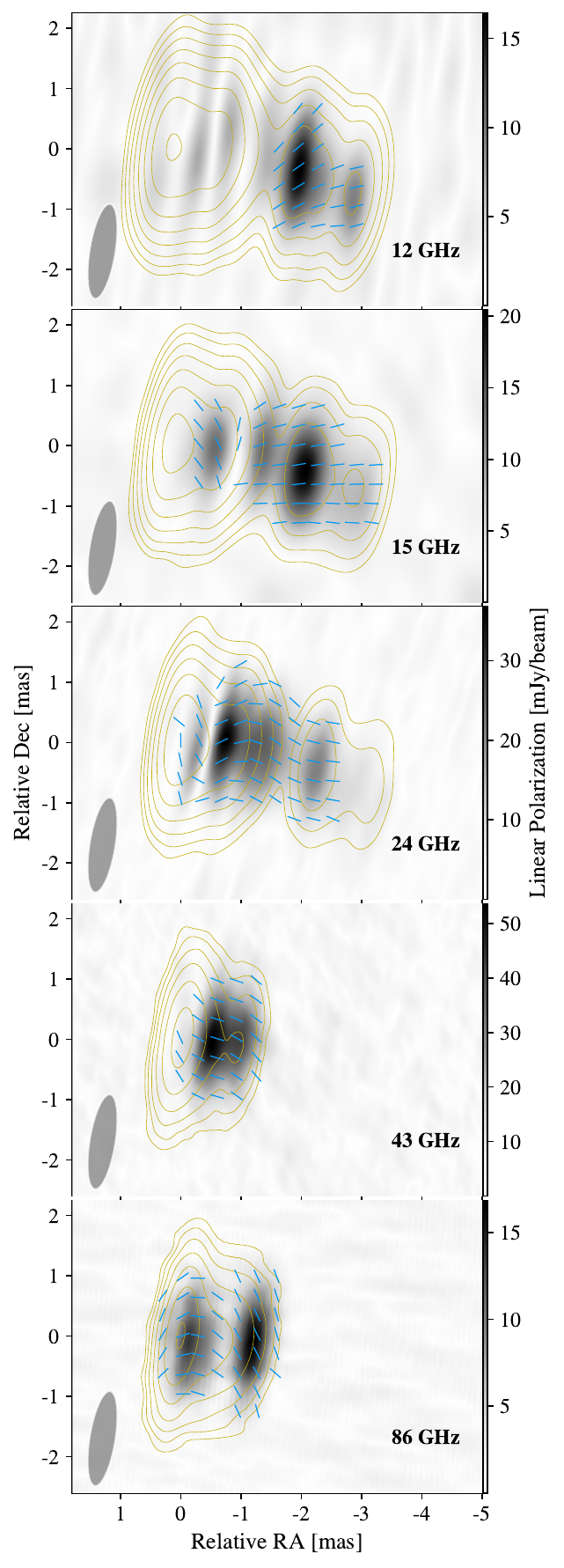}
    \caption{Stokes I contours and linear polarization intensity (shown in gray-scale) of 3C\,120 at the observed frequencies. All images are convolved with a common restoring beam of $1.65\,\mathrm{mas} \times 0.43\,\mathrm{mas}$ at a position angle of $-9.2^\circ$, shown by the gray ellipse. The contours start at $3 \sigma_{I}$ up to the peak increasing by a factor of 2. The blue ticks show the average $\mathrm{EVPA}$ across a $16 \times 16$ pixel region for each frequency. }
    \label{fig:stki}
\end{figure}

The images of Stokes I, Q, and U were generated using the entropy-based stopping-criteria imaging script, as outlined by \citet{Homan2024}. The script is based on the VLBI imaging software \texttt{Difmap} \citep{Shepherd1997}, and images the data using a variety of visibility weightings - specifically, 10 (ultra-uniform), 2 (uniform), and 0 (natural), to balance resolution and sensitivity to extended emission.
 Initial images at each frequency were produced using their natural restoring beams, as listed in Table~\ref{tab:calib}.

To ensure a consistent angular resolution for the analysis of spectral and polarimetric properties (e.g., Faraday rotation and depolarization), all images were subsequently convolved with a common restoring beam corresponding to that of the lowest-frequency (12\,GHz) observation. This beam has a major axis of $1.65\,\mathrm{mas}$, a minor axis of $0.43\, \mathrm{mas}$, and a position angle of $-9.2^\circ$. This approach avoids introducing artificial spectral or polarization gradients due to resolution differences between frequencies. The resulting Stokes I contours and linear polarization images are shown in \cref{fig:stki}

We estimated the uncertainty of Stokes I, Q, and U following the same approach outlined in \citet{Livingston2025}, by finding the root-mean-squared (rms) noise of a $300\times300$ pixel region sufficiently far away from emission of the source and accounting for the influence of residual D-terms as done in \citet{Hovatta2012} in their Eq. B4. In addition, we adopted an absolute flux-density scale uncertainty of 10\% for the 12--43~GHz VLBA+EF observations, following \citet{Livingston2025}, and a conservative uncertainty of 20\% for the 86~GHz GMVA observations \citep[e.g.][]{nair2019, paraschos2022}. These uncertainties were added in quadrature to the image rms when estimating flux-density uncertainties and were propagated into the spectral-index uncertainties. The scatter of D-terms is shown in \cref{tab:calib}. 

To estimate the uncertainty of our EVPA measurements, we took the uncertainty assumed from the median noise in linear polarization ($\sigma_P$), which is ${\sigma_{\mathrm{EVPA}} = \sigma_P/(2 P)}$, and added an additional error based on the scatter of the VLA data around the model of EVPA used for the absolute EVPA calibration. This scatter of the EVPA values is shown in \cref{tab:calib}.

\section{Data Analysis}\label{Sec:3}

This section outlines the analysis applied to the multi-frequency polarimetric VLBI data to extract physical properties of the inner jet of \ttar. Using the aligned Stokes $I$, $Q$, and $U$ images, we investigated the effects of synchrotron opacity and Faraday rotation and derived quantities that constrain the magnetic field structure and strength on parsec scales.

\subsection{Image alignment}\label{subsec:align}

\begin{figure}[!t]
    \centering
    \includegraphics[width=0.9\linewidth, trim= 3 3 100 3,clip]{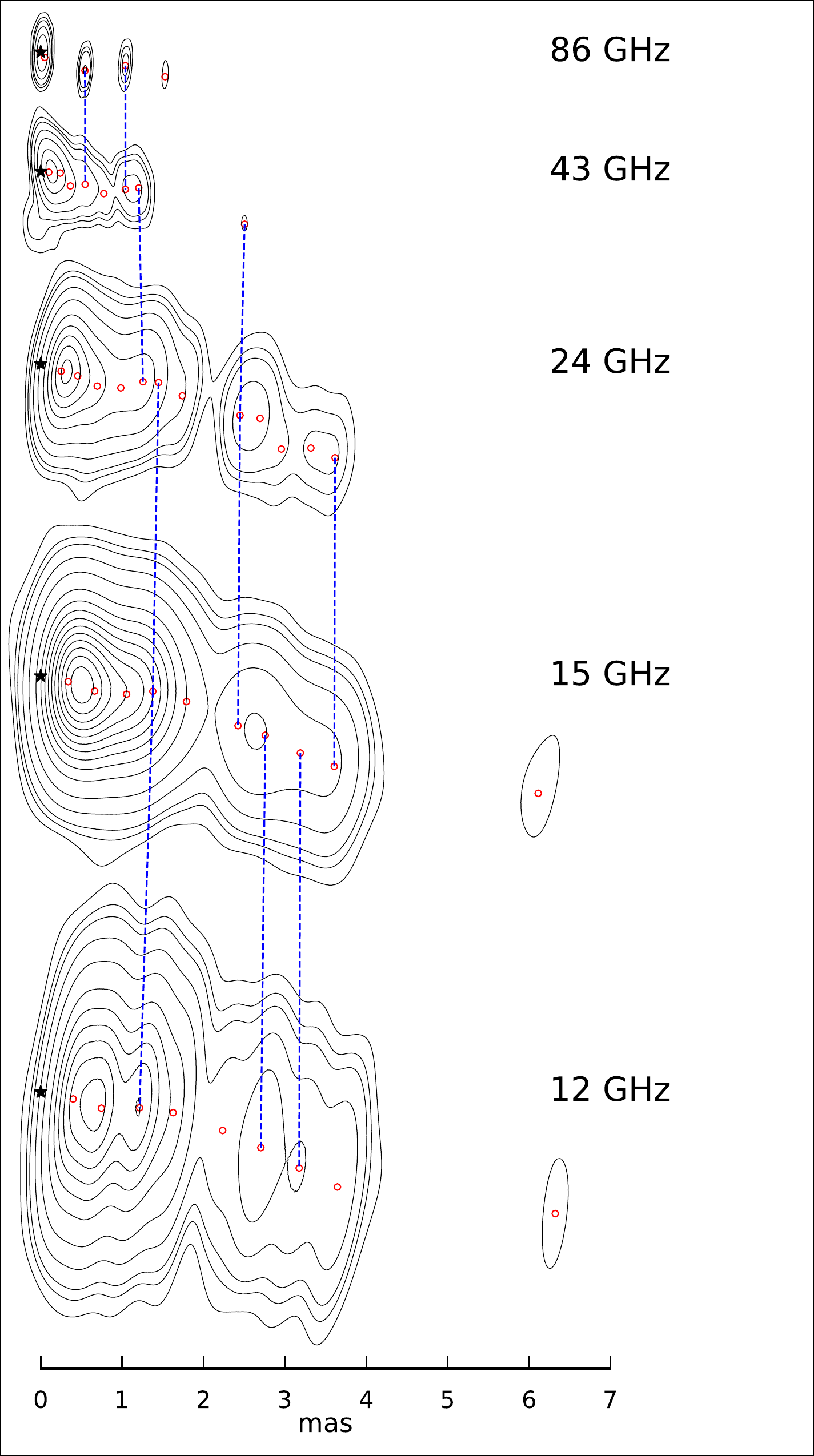}
    \caption{Image components of \ttar at the five observed bands. Red circles indicate the positions of individual modeled jet components superposed on the corresponding band image. The dashed blue lines indicate the components used to align with the subsequent high-frequency images. Black stars indicate the core (i.e., the most upstream modelfit component) position. Contours are plotted at 5, 10, 15, 30, and 60 times the rms noise, followed by levels increasing in steps of 60 times the rms up to the peak intensity of each image. }
    \label{fig:IA}
\end{figure}

In high-angular-resolution VLBI images, the apparent position of the radio core within a relativistic AGN jet is frequency-dependent due to synchrotron self-absorption. As a result of this core shift phenomenon, the apparent radio core shifts further downstream at lower frequencies  \citep[][and references therein]{Lobanov1998}.

Through the use of the \texttt{Difmap} software \citep{Shepherd1997}, we model fit the observed visibilities at each frequency, representing the brightness distribution with a small number of Gaussian components \citep{britzen2007}. This procedure allowed us to recover individual jet components in a parametrized form. The resulting models were used to guide the image alignment across the different frequencies. Assuming that the emission from the jet components is optically thin, we adopted these components as reference points for multi-frequency registration \citep[e.g.,][]{croke2008,fromm2013,lisakov2025}. For each frequency band, we cross-matched the distinct components identified at one frequency with those detected at the adjacent lower frequency, using the 86\,GHz image as the reference. This procedure allows us to register the images relative to the optically thin jet structure, minimizing the positional uncertainty introduced by frequency-dependent core opacity. The latter is effectively determined by the accuracy of positional location, $\sqrt{b_\mathrm{maj}\,b_\mathrm{min}}\, \sqrt{\sigma_\mathrm{rms}/I_\mathrm{peak}}$ of the reference feature, and it varies, in our case, from $\approx 0.04\,\mathrm{mas}$ at 12\,GHz to $\approx 0.01\,\mathrm{mas}$ at 86\,GHz, thus not affecting the quality of the spectral analysis. 
Figure~\ref{fig:IA} shows the image components at each band, with connecting lines highlighting those used for image alignment across frequencies.

\begin{figure*}[!th]
    \centering
    \begin{tabular}{cc}
    \includegraphics[width=0.42\linewidth]{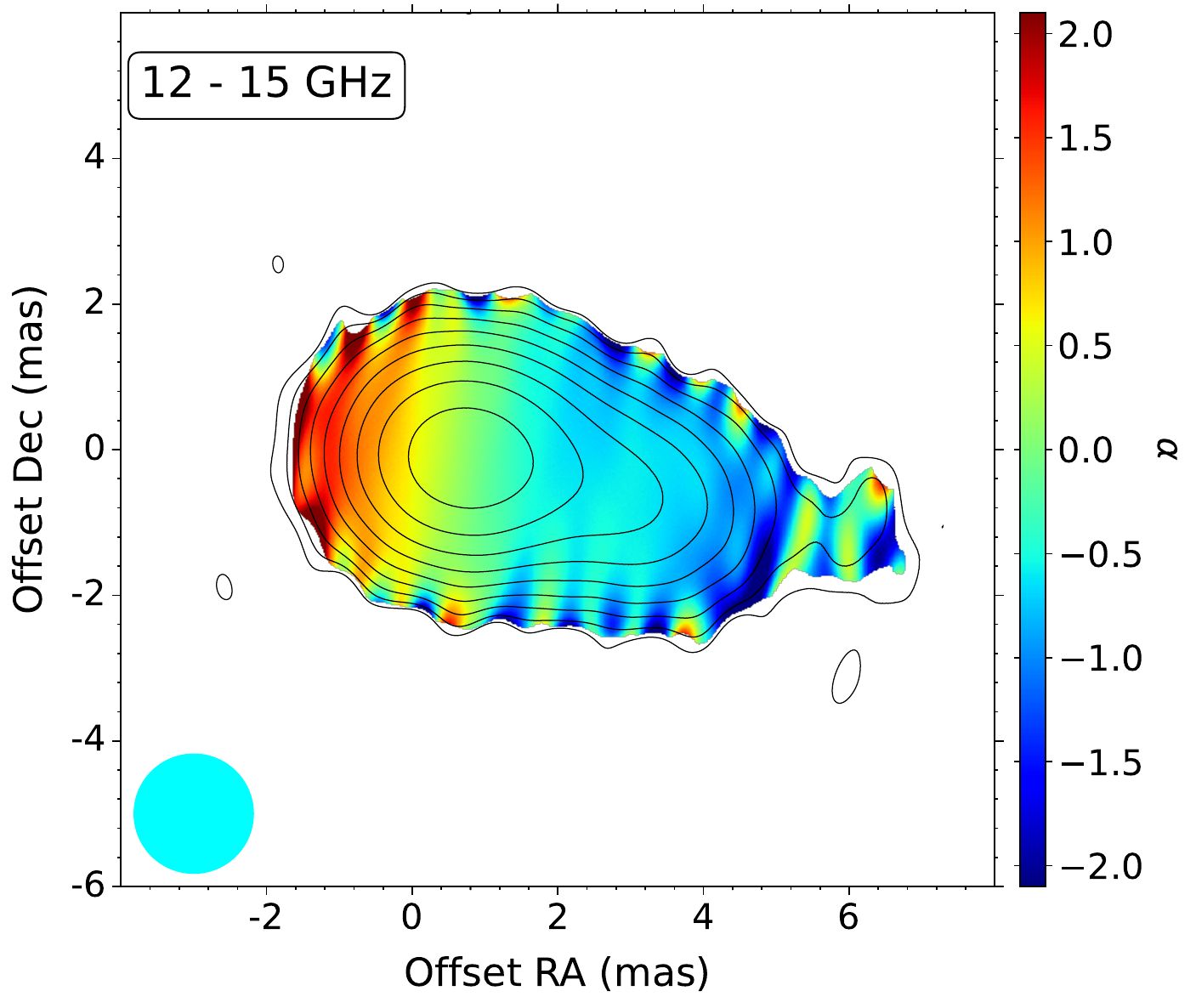}&
    \includegraphics[width=0.42\linewidth]{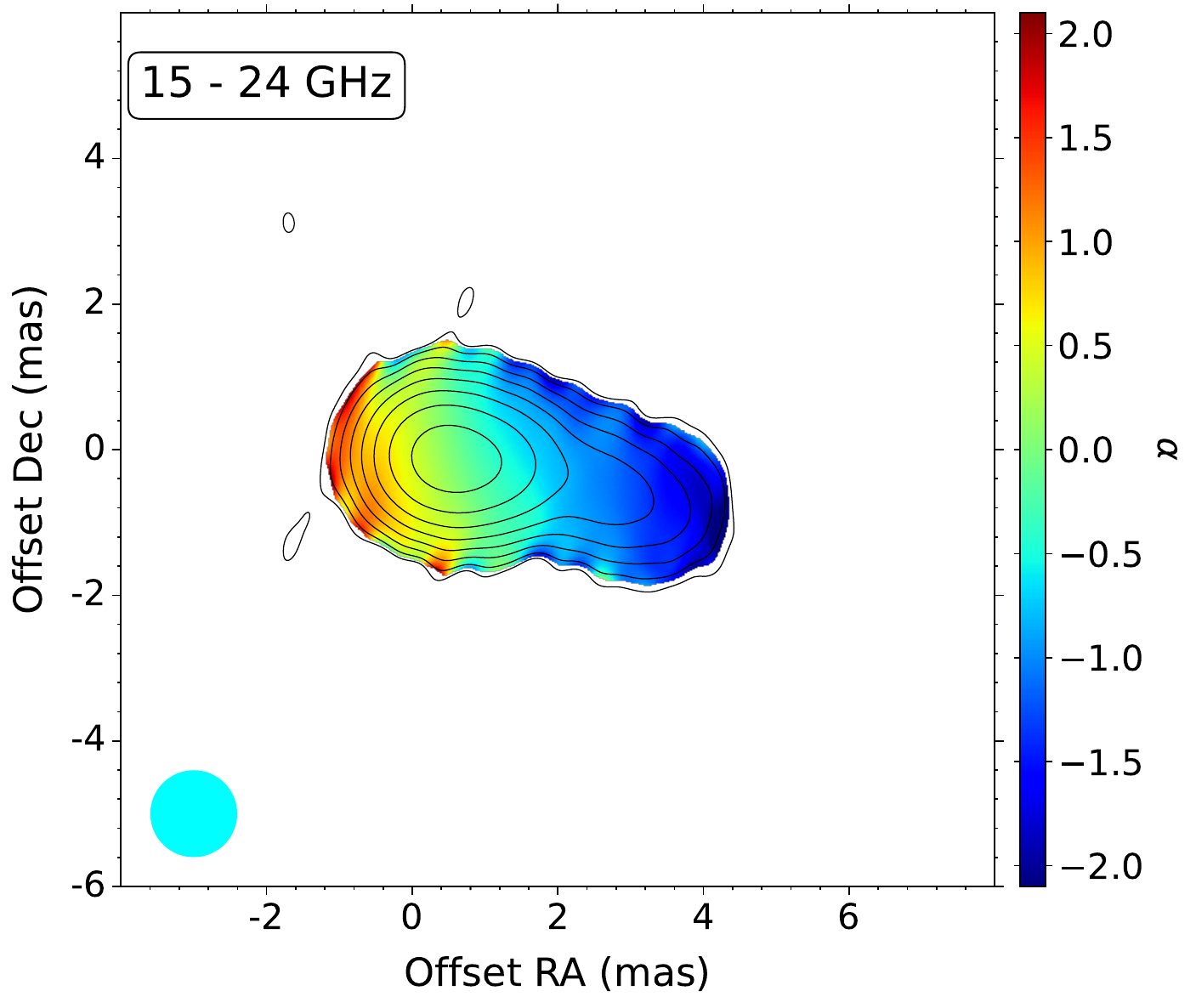}\\
    \includegraphics[width=0.42\linewidth]{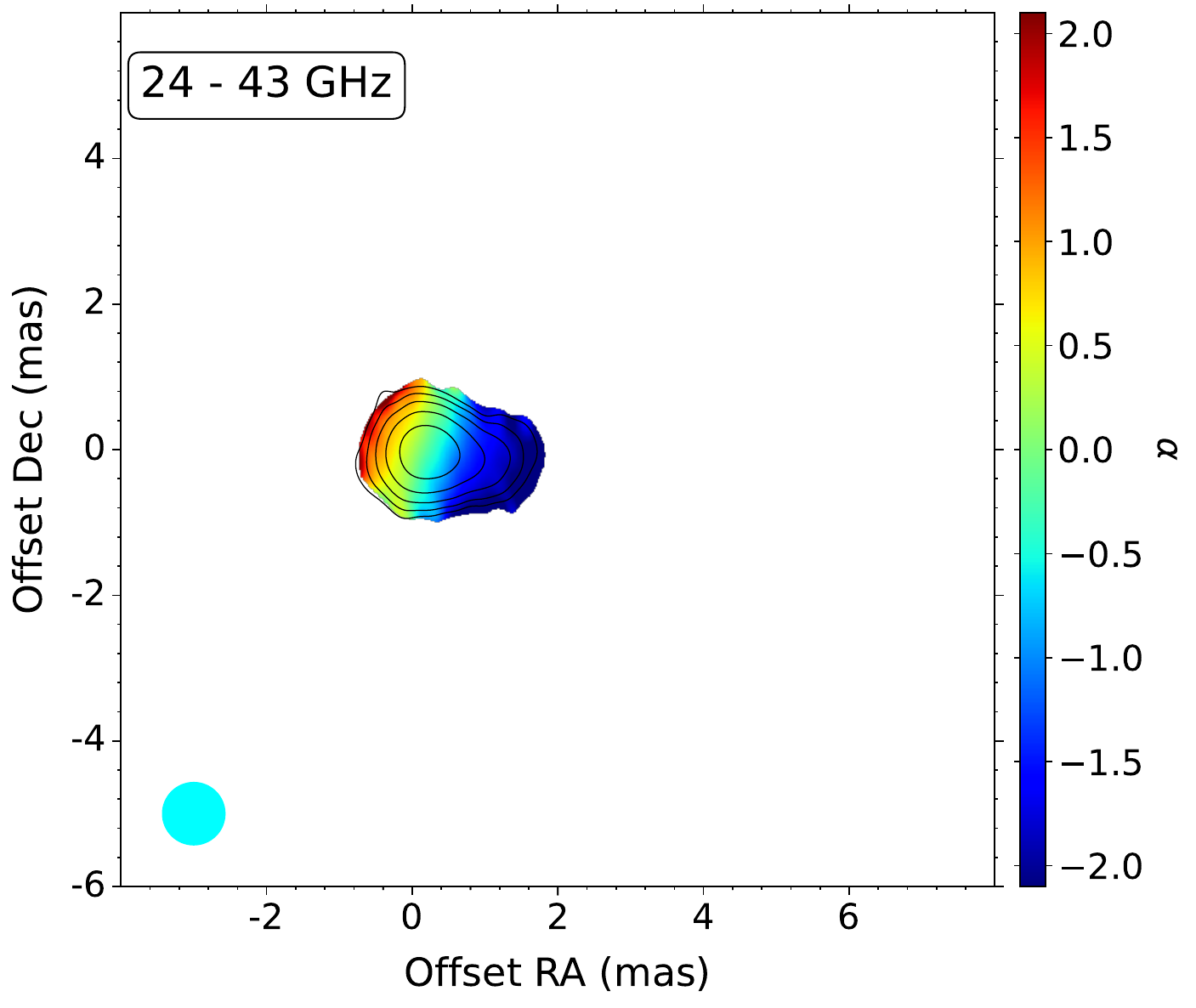}&
    \includegraphics[width=0.42\linewidth]{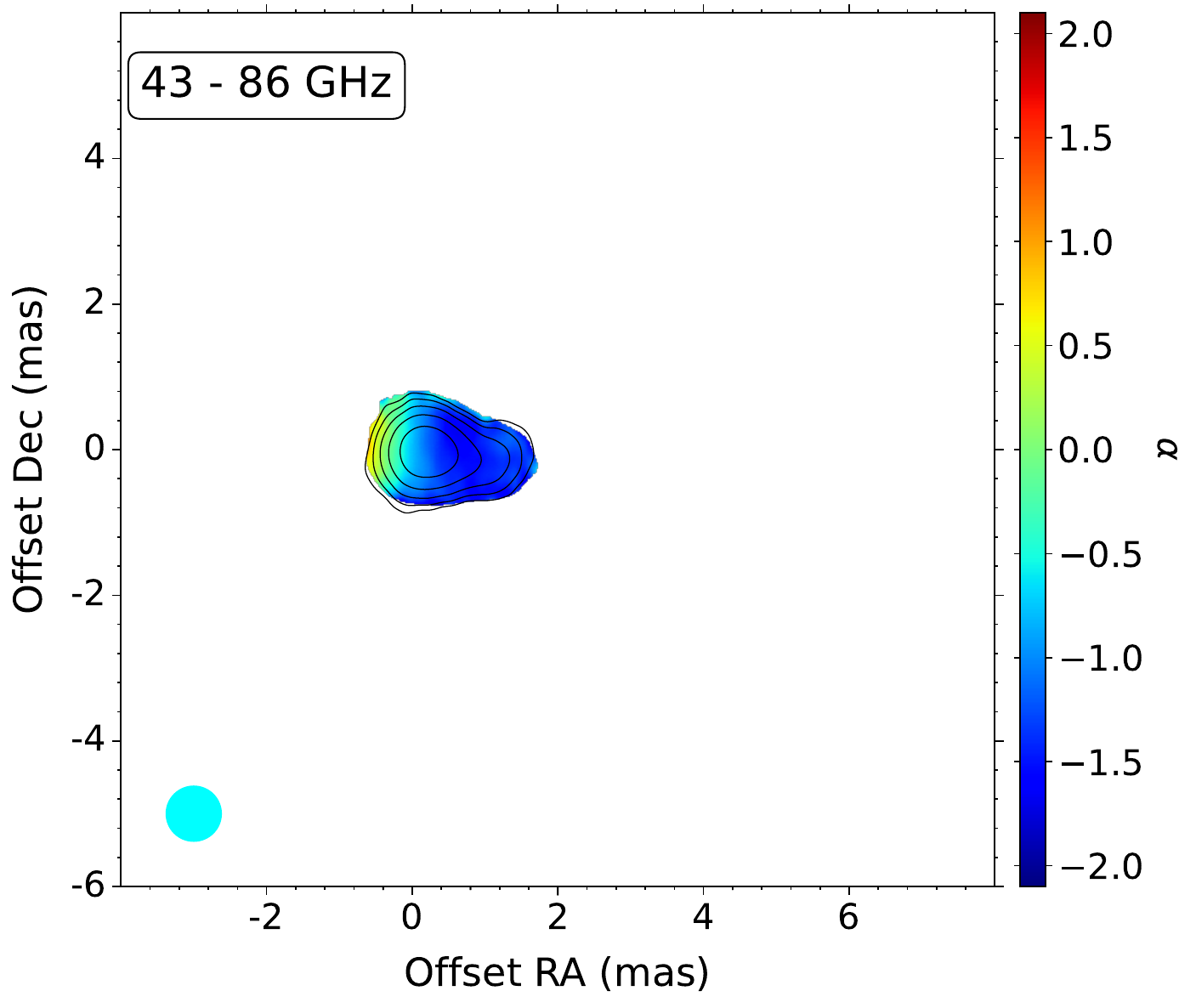}
    \end{tabular}
    \caption{Spectral index map ($\alpha$; $S_\nu\propto\nu^\alpha$) for each subsequent frequency pair estimated following \cref{eq:a}. 
    Contour levels are for the low-frequency intensity map of the corresponding panel and range from three times the noise level to the peak, increasing by a factor of 2. The cyan circle at the bottom-left corner of the panels indicates the common beam size used at both frequencies.  }
    \label{fig:SpTab}
\end{figure*}

\subsection{Spectral index maps}\label{subsec:methspectra} 
Spectral index ($\alpha$) maps were created for each pair of subsequent frequency data, resulting in four spectral index maps in total. These spectral index maps were created after the image alignment process (discussed in \cref{subsec:align}). The individual spectral index map pairs are: 12 and 15~GHz bands ($\alpha_{12-15}$), 15 and 24~GHz bands ($\alpha_{15-24}$), 24 and 43~GHz bands ($\alpha_{24-43}$), and 43 and 86~GHz bands ($\alpha_{43-86}$). To ensure consistent spatial sampling across frequencies, we restricted the imaging to the common $uv$-range of each frequency pair and restored the resulting maps with a common circular beam whose size was set to the semi-major axis of the lower-frequency synthesized beam. A common pixel size was also adopted for the two images in each frequency pair.

The spectral index at each pixel is calculated using:
\begin{equation}\label{eq:a}
    \alpha(\nu_{\mathrm{low-high}}) = \frac{\log(S_{\nu_{\mathrm{high}}}/S_{\nu_{\mathrm{low}}})}{\log(\nu_{\mathrm{high}}/\nu_{\mathrm{low}})},
\end{equation}
where $S_{\nu}$ is the Stokes I flux density at a frequency $\nu$. Pixels where the intensity falls below three times the rms noise level in either image are masked out to ensure reliable spectral index estimates. The resulting spectral index maps are shown in~\cref{fig:SpTab}.

\subsection{Core Shift}
\label{sec:core_shift}
Variable opacity along the jet leads to frequency dependence of the apparent position of the VLBI core, and for a conical jet \citep{Koenigl1981} this effect follows a power-law dependence:
\begin{equation}\label{eq:cs}
r\propto\nu^{-1/k_r},
\end{equation}
where $k_r$ reflects the jet and emission properties. In particular, a value $k_r = 1$ implies the equipartition between the energy densities of the magnetic field and the emitting particles \citep{1979ApJ...232...34B}. Measuring this shift across multiple frequencies allows us to probe the magnetic field strength and to estimate the separation between the observed core and the central black hole \citep{Lobanov1998,fromm2013,Nokhrina2024}.

The image alignment procedure described in~\cref{subsec:align} enables the measurement of the core shift across the observed frequencies. The maps are first registered using cross-identified optically thin jet components. After alignment, the core position at 86~GHz, corresponding to the most upstream component, is adopted as the reference origin. We then measure the positional offset of the core at each lower frequency relative to this fixed reference. This offset defines the core shift magnitude ($\Delta r$) and its position angle (PA), measured from north through east on the sky. The resulting values are listed in Table~\ref{tab:cshifts}.

\begin{figure}[!hb]
    \centering
    \includegraphics[width=0.90\linewidth, trim= 2 2 2 2,clip]{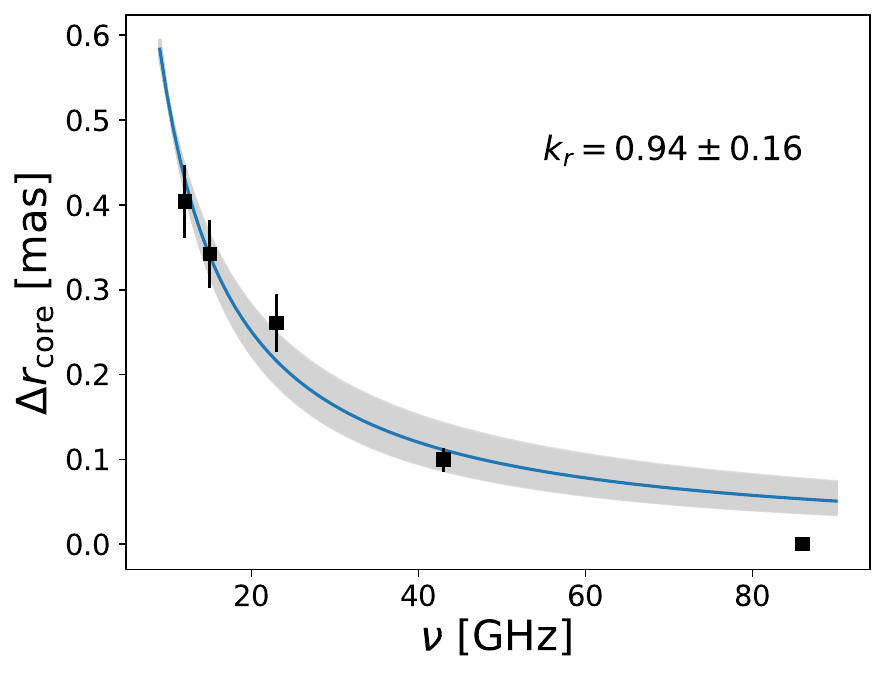}
    \caption{Fit of the core separation $r$ as a function of frequency, used to derive the core shift index $k_r$. The 86\,GHz core is used as the reference point and not included in the fit. }
    \label{fig:CS}
\end{figure}

Since~\cref{eq:cs} becomes linear in logarithmic scale, we fit the measured $r$ values as a function of frequency using a linear least-squares method in log–log space. To account for residual inter-frequency alignment and structural effects not captured by the formal positional uncertainties, we introduced a frequency-dependent systematic term, scaled to the synthesized beam, for each band. Specifically, we increased this term in steps of 1\% of the minor axis of the corresponding synthesized beam and added it in quadrature to the statistical errors. A reduced $\chi^2 \approx 1$ is effectively achieved when the systematic component reaches 10\% of the beam minor axis. The resulting uncertainty budget of the $\Delta r$ measurements is therefore dominated by this effective systematic term. The best-fit relation (Fig.~\ref{fig:CS}) yields $k_r = 0.94 \pm 0.16$.

\begin{table*}
    \centering
    \caption{Core shift values relative to the highest-observed frequency.}
    \label{tab:cshifts}
    \begin{tabular}{@{\extracolsep{8pt}}cccccccccc}
    \hline\hline
      $\nu_{\rm ref}$   & \multicolumn{2}{c}{43 GHz}  & \multicolumn{2}{c}{24 GHz} & \multicolumn{2}{c}{15 GHz}&\multicolumn{2}{c}{12 GHz}\\\cline{2-3}\cline{4-5}\cline{6-7}\cline{8-9}
         &  $\Delta r$ & PA  &  $\Delta r$ & PA   & $\Delta r$ & PA   & $\Delta r$ & PA   \\
     (GHz)& (mas) & ($^{\circ}$)& (mas) & ($^{\circ}$)&(mas) & ($^{\circ}$)&(mas) & ($^{\circ}$)\\
    \hline
     86    & $0.099\pm0.014$ & --93.5 &$0.261\pm0.034$  & --105.5 &$0.342\pm0.040$  &--99.2  &$0.404\pm0.043$  & --99.6 \\
    \hline\hline
    \end{tabular}
\end{table*}

\subsection{Turnover frequency}
\label{sec:turnover_map}

\begin{figure}
    \centering
    \includegraphics[width=1.0\linewidth, trim= 2 2 2 2,clip]{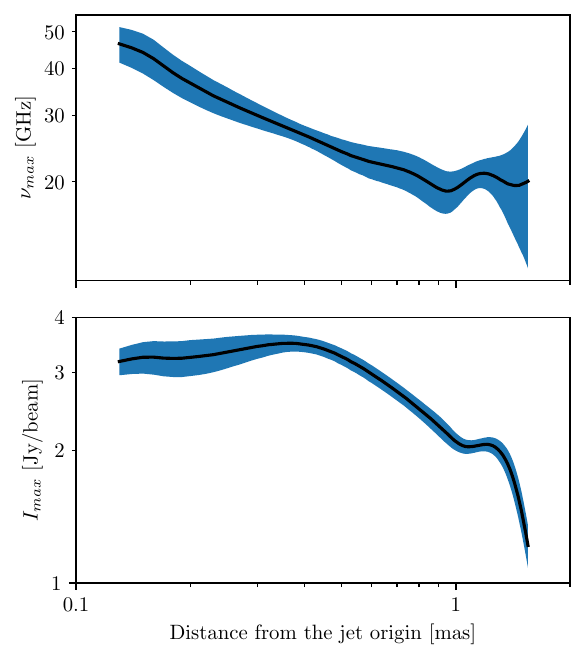}
    \caption{Longitudinal profiles of the synchrotron turnover frequency (top) and turnover intensity (bottom) along the 3C\,120 jet. The uncertainties are shown with blue shaded areas.}
    \label{fig:nu_I_profiles}
\end{figure}

\begin{table*}
\centering
\caption{Detectable angular-size estimates and $uv$-coverage of a jet area 1\,mas from the VLBI core of the 3C\,120.}
\label{tab:uv_resolution_limits}
\small
\setlength{\tabcolsep}{3pt}
\begin{tabular}{cccrrrrrrrc}
\hline\hline
$\nu$ & $I_{\rm ref}$ & $\sigma$ & SNR &
$d_{\min}$ & $d_{\max}$ &
\multicolumn{2}{c}{Data $uv$ range} &
\multicolumn{2}{c}{Estimated $uv$ limits} &
Hard-cut loss \\
(GHz) & \multicolumn{2}{c}{(mJy\,beam$^{-1}$)} & &
(mas) & (mas) &
\multicolumn{2}{c}{(M$\lambda$)} &
\multicolumn{2}{c}{(M$\lambda$)} & (\%) \\
 & & & & & & $uv_{\min}$ & $uv_{\max}$ &
$uv_{\min}^{\rm size}$ & $uv_{\max}^{\rm size}$ & \\[0.5ex]
\hline
12 & 823 & 1.7 & 490 & 0.014  & 380 &
13.3 & 352  & 0.5 & 15000 & 34 \\
15 & 714 & 1.3 & 560 & 0.010  & 340 &
17.8 & 444  & 0.6 & 20000 & 29 \\
24 & 589 & 1.4 & 410 & 0.008 & 160 &
29.0 & 679  & 1.3  & 26000 & 24 \\
43 & 381 & 0.5 & 830 & 0.003 & 190 &
56.3 & 1240 & 1.1  & 67000 & 61 \\
86 & 189 & 1.6 & 120 & 0.004 & 10 &
67.3 & 2804 & 20   & 58000 & 65 \\
\hline
\end{tabular}

\begin{minipage}{\textwidth}
\footnotesize
\textit{Notes.}
$I_{\rm ref}$ is the maximum intensity at 1\,mas from the
VLBI core at a given frequency $\nu$; $\sigma$ is the full residual-map standard deviation.
Detectable size estimates use ${\rm SNR}=I_{\rm ref}/\sigma$ and
\citet{2005astro.ph..3225L,2015A&A...574A..84L}.
Estimated $uv$ limits are
$1/d_{\max}$ and $1/d_{\min}$.
Hard-cut losses refer to the number of flagged visibilities due to the $uv$-clipping with common range of $67$--$352$\,M$\lambda$.
All images have a restoring beam of
$1.6\,\times0.4$\,mas$^2$ at PA $=-9^\circ$.
\end{minipage}
\end{table*}

The synchrotron turnover frequency provides a direct tracer of the magnetic field strength in the emitting region. With quasi-simultaneous VLBI images at five frequencies, our data set enables a spatially resolved study of the evolution of the turnover frequency along the jet. A similar analysis was presented by \citet{1998A&AS..132..261L}, whose methodology we closely follow.

{
Prior to the spectral analysis, all images were convolved with a common restoring beam corresponding to the lowest-frequency (12\,GHz) observation in order to ensure a consistent angular resolution across the frequency range and to minimize artificial spectral variations caused by differences in beam size.
We did not impose a hard common $uv$-range cut, since doing so would discard a substantial fraction of the 43 and 86\,GHz visibilities and consequently reduce the signal-to-noise ratio and dynamic range at the frequencies that provide the strongest constraints on the optically thin spectrum and the synchrotron turnover. Although differences in $uv$-coverage can introduce systematic biases, as demonstrated by \citet{2013A&A...557A.105F}, in our case the reliably measured turnover-frequency distribution is confined to the inner $\sim 1.5$\,mas of the jet, where the signal-to-noise ratio is high. These angular-scale constraints impose particularly strict restrictions on the $uv$-clipping procedure, especially at higher frequencies. This motivates a more flexible, adaptive approach based on the interferometer's resolution limits.

Following \citet{2005astro.ph..3225L, 2015A&A...574A..84L}, we estimated the minimum and maximum resolvable angular scales of the interferometer and used these limits to assess the applicability of adaptive $uv$-clipping. The quantitative results of this analysis are presented in Table~\ref{tab:uv_resolution_limits}. As shown in the table, applying a hard $uv$-range cut would result in the loss of a substantial fraction of the visibilities, typically around $30\%$ and reaching up to $65\%$ at 86\,GHz. In contrast, adopting an adaptive approach based on the estimated resolution limits allows us to retain nearly all available visibilities. For the region analyzed here, the corresponding $uv$-clipping limits lie outside the range of sampled baselines, indicating that no additional clipping is necessary. The only exception is the 86\,GHz data, for which the estimated minimum baseline is $\approx 20\,\textrm{M}\lambda$, whereas the shortest baseline present in the observations is $\approx 13\,\textrm{M}\lambda$. However, these baselines probe angular scales of order $\sim 10$\,mas, substantially larger than the region over which the turnover frequency is measured. We therefore expect this discrepancy in $uv$-coverage to have a negligible effect on our measurements.
This conclusion is further supported by the simulations of \citet{2013A&A...557A.105F}, which demonstrate that spectral biases introduced by differences in $uv$-coverage are strongly reduced in regions with high signal-to-noise ratios and, under such conditions, are expected to remain smaller than the uncertainties associated with fitting the turnover frequency.
}
To account for the frequency-dependent VLBI core shift, all images were aligned with respect to the 86\,GHz core position. This registration ensures that corresponding pixels at different frequencies sample the same physical regions of the jet. A spectral data cube was then constructed, such that each spatial pixel contains the radio spectrum used for the subsequent turnover-frequency fitting.

The spectrum in each pixel was fitted with a homogeneous synchrotron self-absorption model (e.g., \citealt{Pacholczyk1970}; \citealt{Rybicki1986}):
\begin{equation}
    I_{\nu} = I_{1} \left(\frac{\nu}{\nu_{1}}\right)^{\alpha_{\mathrm{t}}}
    \left[
    1 - \exp\left(-\left(\frac{\nu_{1}}{\nu}\right)^{\alpha + \alpha_{\mathrm{t}}}\right)
    \right],
    \label{eq:synchrotron_spectrum}
\end{equation}
where $I_{1}$ and $\nu_{1}$ denote the intensity and frequency at which the optical depth equals unity ($\tau_{\nu_1}=1$), $\alpha$ is the optically thin spectral index ($I_\nu \propto \nu^{\alpha}$), and $\alpha_{\mathrm{t}}$ is the optically thick spectral index. Owing to the limited number of available frequency points, we fixed $\alpha_{\mathrm{t}}=5/2$, the theoretical value for a homogeneous synchrotron source, while $\alpha$ was treated as a free parameter in the fit.

The fitted parameters $I_{1}$ and $\nu_{1}$ do not correspond directly to the spectral peak. The turnover frequency $\nu_{m}$ is defined as the frequency at which the spectrum reaches its maximum and is obtained by setting $dI_\nu/d\nu=0$. This leads to a transcendental equation for the optical depth at the peak, $\tau_{m}=\tau(\nu_{m})$. Rather than solving this equation explicitly for each pixel, we adopt the approximation given by \citet{Pacholczyk1970} and \citet{1991bja..book.....H}, valid for $0.2 \leq |\alpha| \leq 1.0$\footnote{Values that are also consistent with those obtained in our spectral indices maps (\cref{fig:SpTab}).}:
\begin{equation}
    \tau_{m} \simeq \frac{2}{3}|\alpha|.
\end{equation}
The turnover frequency and intensity are then given by
\begin{equation}
    \nu_{m} = \tau_{m}^{-\frac{1}{\alpha + \alpha_{\mathrm{t}}}} \, \nu_{1},
    \label{eq:turnover_frequency}
\end{equation}
\begin{equation}
    I_{m} =
    \left( \frac{\nu_{m}}{\nu_{1}} \right)^{\alpha_{\mathrm{t}}}
    \left( \frac{1 - e^{-\tau_{m}}}{1 - e^{-1}} \right)
    I_{1}.
    \label{eq:turnover_intensity}
\end{equation}

All of the above expressions are derived under the assumption of a homogeneous emitting region. In a stratified, partially unresolved jet, the derived turnover parameters should therefore be regarded as effective, beam-averaged quantities. Nevertheless, this approach provides a useful first-order characterization of the longitudinal evolution of the synchrotron opacity and magnetic field.

The spectral fitting was performed using least-squares minimization. We restricted the analysis to pixels where emission at all five frequencies exceeded a $5\sigma$ threshold.

Since the jet is not transversely resolved, we present one-dimensional longitudinal profiles of the turnover frequency and turnover intensity along the jet in \cref{fig:nu_I_profiles}. Due to synchrotron opacity, the 86\,GHz core probes regions upstream of the cores observed at lower frequencies. Consequently, emission detected near the 86\,GHz core may correspond, at lower frequencies, to regions where emission is expected to be self-absorbed. This convolution and core-blending effect can artificially introduce upstream emission in the intensity maps and bias the spectral fits. In particular, we observe an artificial decrease in the turnover frequency upstream of the core, leading to an unphysical flattening of the derived magnetic-field profile. To mitigate this effect, we excluded the region upstream of the core farther than two-thirds of the projected beam size at the lowest observing frequency.

{

\subsection{Faraday rotation and depolarization}
\label{sec:faraday_depol}

The Faraday rotation and depolarization analyses follow the procedure described in detail by \citet{Livingston2025}, who applied the same methodology to the NRAO\,150 observations obtained within the same multi-frequency VLBI experiment. Here, we summarize the procedure and specify the selection criteria and corrections adopted for 3C\,120.

Following \citet{Sarala2001}, we determined the observed rotation measure, $\mathrm{RM_{obs}}$, using a circular-statistics approach that accounts for the $n\pi$ ambiguity of the EVPA. We minimized
\begin{equation}
    \chi^2_{\mathrm{circ}} =
    \sum^{n_{\nu}}_{i}
    \frac{
    1-\cos\left(2[\mathrm{EVPA}-\mathrm{RM_{obs}}\lambda^2-\mathrm{EVPA_0}]\right)}
    {1-\cos(2\sigma_{\mathrm{EVPA}})},
    \label{eqn:circstats}
\end{equation}
where $n_{\nu}$ is the number of frequencies with polarization information and $\mathrm{EVPA_0}$ is the Faraday-corrected EVPA. The latter is obtained analytically during the minimization, as described by \citet{Sarala2001} and \citet{Livingston2025}, leaving $\mathrm{RM_{obs}}$ as the only parameter that needs to be searched numerically.

We performed the fit for pixels with polarized intensity exceeding $3\sigma_{\rm P}$ and total intensity exceeding $5\sigma_{\rm I}$ at at least two frequencies. For pixels detected at more than two frequencies, fits with $\chi^2_{\mathrm{circ}}$ above the 95\% confidence limit were rejected, since significant departures from a $\lambda^2$ dependence may indicate more complex Faraday rotation \citep{Hovatta2012}.

To obtain the intrinsic rotation measure of 3C\,120, we corrected $\mathrm{RM_{obs}}$ for the Galactic foreground and cosmological redshift. The intergalactic contribution is expected to be only $\sim1$--$10$\,rad\,m$^{-2}$ \citep{OSullivan2017} and is negligible compared with the $\sim10^3$\,rad\,m$^{-2}$ values observed on parsec scales in 3C\,120 \citep{Zavala2002}. Using the catalog of \citet{VanEck2023}, we estimate a Galactic contribution of $\mathrm{RM_{MW}}=23$\,rad\,m$^{-2}$, with a standard deviation of $31$\,rad\,m$^{-2}$ within $2^{\circ}$ of 3C\,120. We therefore calculate
\begin{equation}
    \mathrm{RM_{int}}
    =
    \left(\mathrm{RM_{obs}}-\mathrm{RM_{MW}}\right)(1+z)^2 .
\end{equation}

As a complementary diagnostic of the Faraday-rotating medium, we modeled the wavelength dependence of the fractional polarization following \citet{Hovatta2012} and \citet{Livingston2025},
\begin{equation}
    \log m = \log m_0 + b\lambda^4,
    \label{eq:depol}
\end{equation}
where $m_0$ is the extrapolated fractional polarization at $\lambda=0$ and $b$ is the depolarization parameter in units of $\mathrm{m^{-4}}$. Negative values of $b$ correspond to depolarization toward longer wavelengths, whereas $b>0$ describes inverse depolarization, which can arise from more complex or internal Faraday-rotation geometries \citep{Homan2012,Hovatta2012}. We use the relation between $|b|$ and $2\mathrm{RM}^2$ as an additional diagnostic for distinguishing depolarization associated with the emitting region from that produced by unresolved external RM fluctuations, following \citet{Hovatta2012} and \citet{Livingston2025}.

The resulting intrinsic RM distribution is shown in \cref{fig:rm}, while representative EVPA--$\lambda^2$ fits for the four marked locations are presented in \cref{fig:rm_pixel}, together with the corresponding observed rotation measures, $\mathrm{RM_{obs}}$, their uncertainties, and the fitted $\mathrm{EVPA}_0$ values. The corresponding maps of $b$, $m_0$, and $b/(2\mathrm{RM}^2)$ are shown in \cref{fig:bmbr}.
}

\section{Results and discussion} %
In this section, we discuss the linear polarization, Faraday rotation, $\mathrm{EVPA_0}$, depolarization, spectral index, core shift, and turnover frequency of 3C\,120. We aim to understand the geometry of the magnetic field in its jets.

\subsection{Linear polarization and intrinsic EVPA structure}
Maps of linear polarization and Stokes~$I$ of 3C~120 at 12--86~GHz are presented in \cref{fig:stki}. At the two lowest frequencies (12 and 15~GHz), the peak polarized intensity is located approximately 2~mas downstream of the core. This feature persists at 24~GHz, although its polarized intensity is reduced by roughly a factor of three, and it is no longer detected at 43~GHz. At 24 and 43~GHz, the brightest polarized emission is instead observed at $\sim$0.5~mas from the core; this region is faintly polarized at 15~GHz and not detected at 12~GHz.

At all frequencies below 86~GHz, no polarized emission is detected at the core position. In contrast, at 86~GHz polarized emission is observed on both sides of the core, separated by a depolarized ``canal'' coincident with the core itself. A similar depolarization canal is also seen at 24~GHz at the polarized feature located $\sim$0.5~mas from the core. Downstream of both depolarization canals, the EVPA exhibits a distinct rotation toward values close to $45^{\circ}$.

To assess the intrinsic polarization structure, we constructed maps of the Faraday-corrected EVPA, $\mathrm{EVPA_0}$ (\cref{fig:rm}). The observed EVPA rotations occur close to regions of optically thick emission and to transitions between optically thick and optically thin regimes (\cref{fig:SpTab}). In such regions, changes in the relationship between the observed EVPA and the plane-of-sky magnetic-field orientation are expected \citep{Pacholczyk1970,Kosogorov2024}.

The observed polarization structure is qualitatively consistent with the general trends reported by \citet{Zobnina2023} in their multi-epoch VLBI study of parsec-scale AGN jets. They found that the EVPA orientation typically exhibits greater temporal variability in the VLBI core than in downstream jet regions, potentially due to unresolved component blending and changes in the magnetic-field structure. In our observations of 3C\,120, the lack of detectable core polarization at frequencies below 86\,GHz, together with the complex EVPA structure in the innermost jet and a more coherent EVPA orientation farther downstream, is compatible with this general picture. The strong Faraday rotation and depolarization measured close to the core may further contribute to the observed polarization complexity.

\subsection{Spectral index distribution}

The spectral index maps between adjacent frequency pairs are shown in \cref{fig:SpTab}. As expected for a radio-loud AGN jet, the emission close to the VLBI core exhibits flat to inverted spectra ($0.0\lesssim \alpha\lesssim +0.5$), while the downstream jet is characterized by a progressively steeper, optically thin spectral index ($\alpha\sim-1.0$). This behavior is consistent with synchrotron self-absorption dominating in the core region and optically thin synchrotron emission in the extended jet.

The location of the flat-spectrum region coincides with the frequency-dependent VLBI core positions inferred from the core-shift analysis, providing an independent consistency check on the image alignment and opacity corrections. Transitions in spectral index along the jet also spatially correlate with changes in polarized intensity, EVPA orientation, and depolarization behavior discussed in subsequent sections, supporting a physical connection between synchrotron opacity, Faraday effects, and the observed polarization structure.

Although no unusual spectral features are observed, the spectral index maps play a key role in validating the assumptions underlying the synchrotron self-absorption modeling and in interpreting the magnetic-field strength profile derived in \cref{sec:turnover_map} and \cref{sec:B_profile}.

\subsection{Faraday rotation in the inner jet of 3C~120}

\begin{figure*}
    \centering
    \includegraphics[width=2\columnwidth]{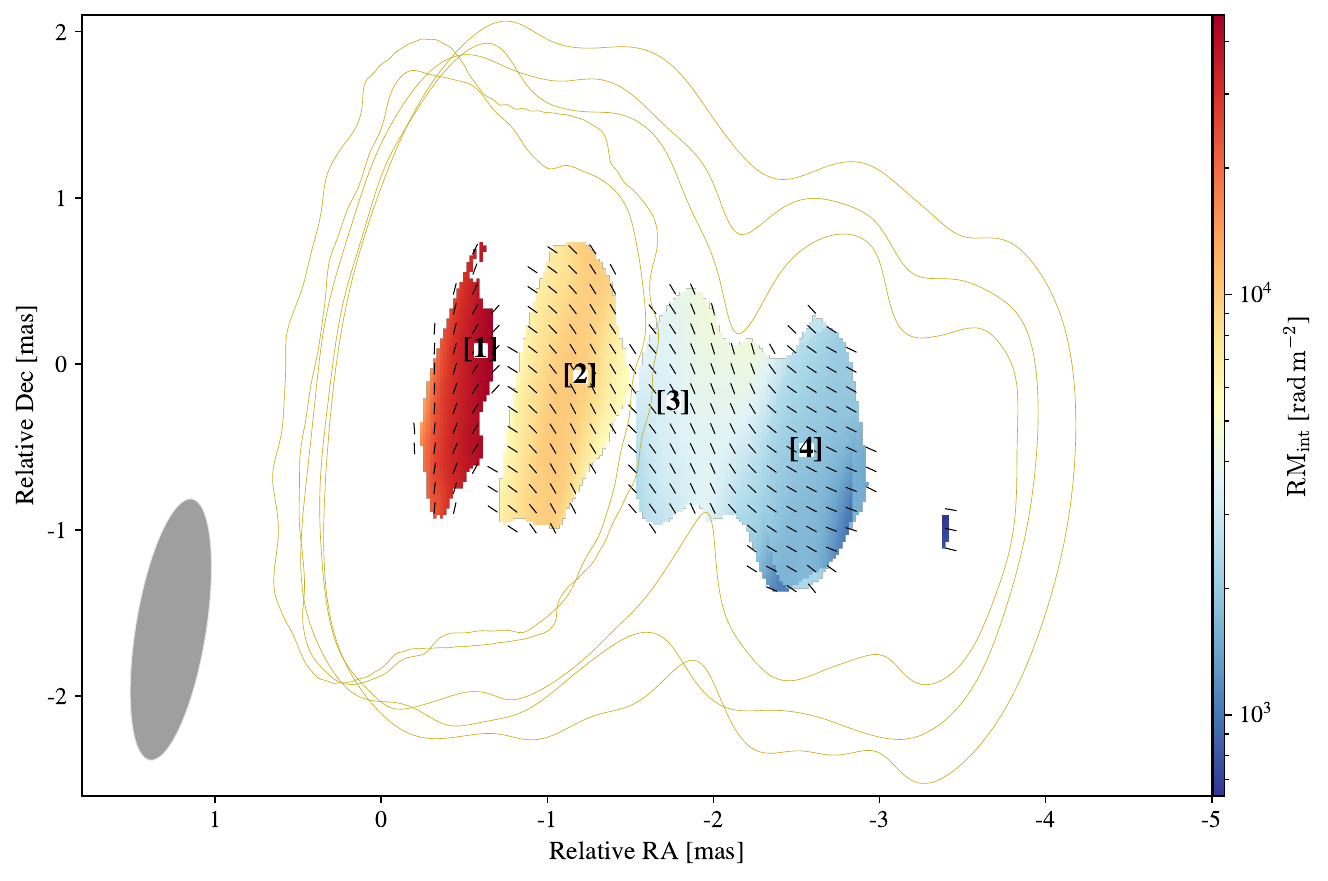}
    \caption{Map of $\mathrm{RM_{int}}$ and $\mathrm{EVPA_0}$. The tick markers show the average $\mathrm{EVPA_0}$ across a $3 \times 3$ pixel region. The contours are the lowest Stokes I contour levels for all frequencies as shown in \protect\cref{fig:stki}. The observed EVPA against $\lambda^2$ for the four pixels marked by numbers 1, 2, 3, and 4 are plotted in \cref{fig:rm_pixel}. The beam size (gray ellipse) is the same as in \cref{fig:stki}.
    }
    \label{fig:rm}
\end{figure*}

\begin{figure*}
    \centering
    \includegraphics[width=2\columnwidth]{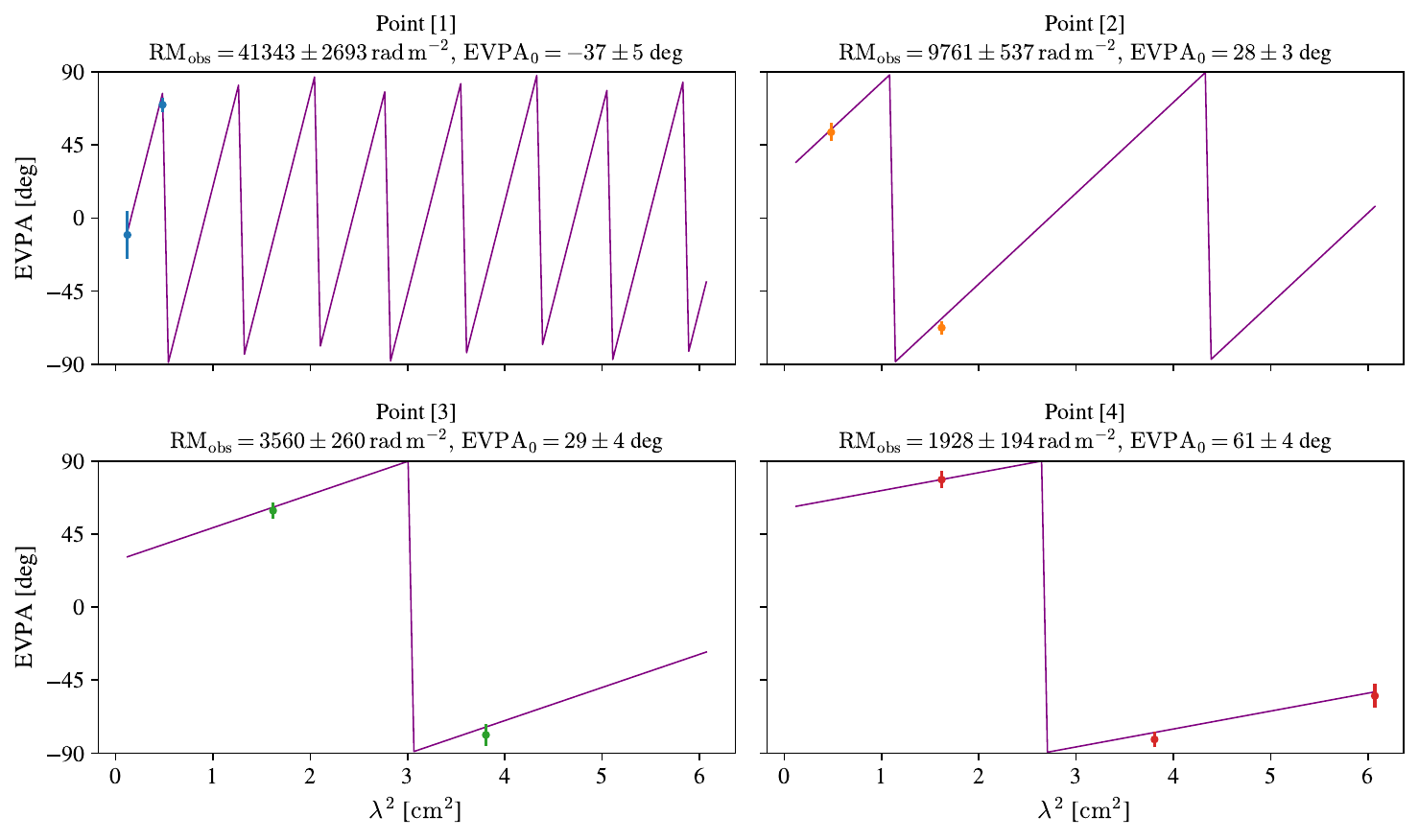}
    \caption{Observed EVPA as a function of $\lambda^2$ for four representative pixels marked by 1–4 in \cref{fig:rm}. The observed rotation measure ($\mathrm{RM_{obs}}$), its uncertainty, and the intrinsic polarization angle ($\mathrm{EVPA}_0$) with its uncertainty are indicated above each panel. The purple lines represent the best-fitting Faraday rotation models.}
    \label{fig:rm_pixel}
\end{figure*}

\begin{figure}
    \centering
    \includegraphics[width=1\columnwidth]{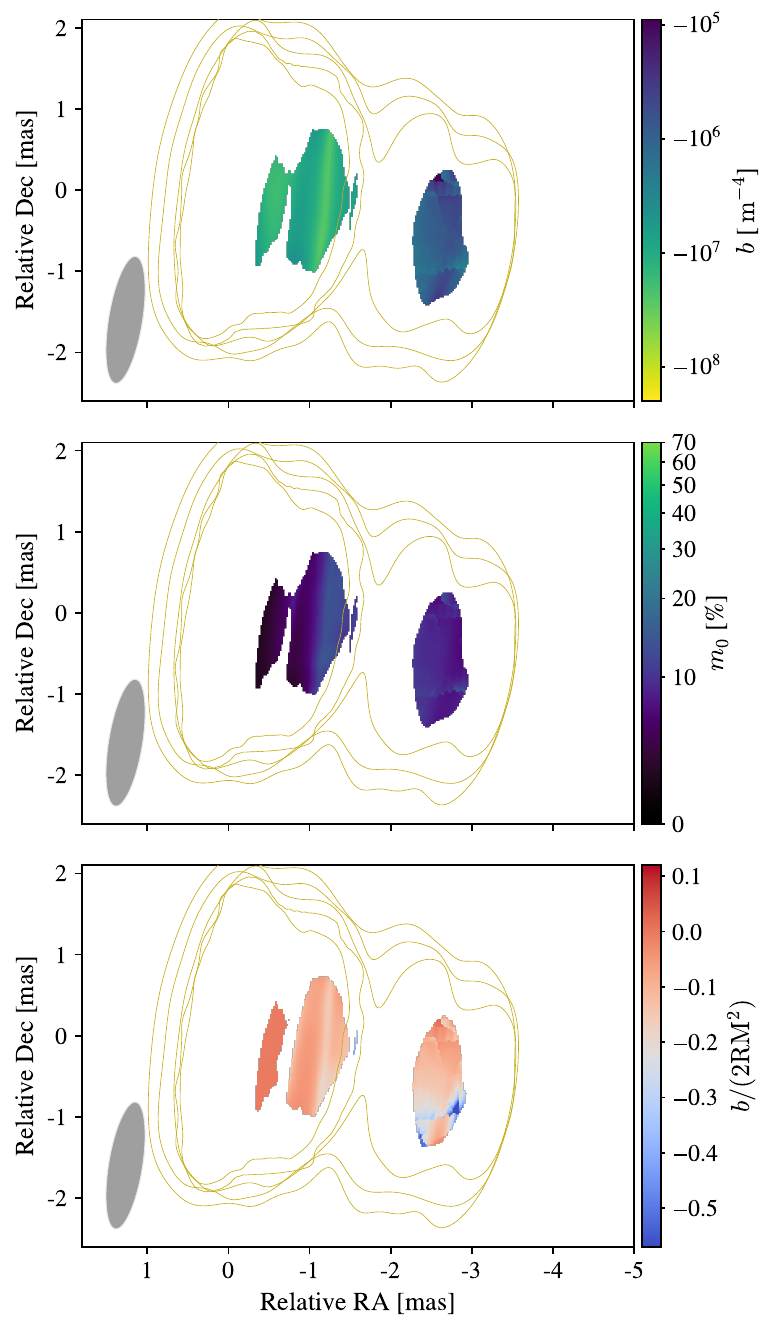}
    \caption{Intrinsic depolarization and polarization structure in the inner jet of 3C\,120. Maps of intrinsic depolarization $b$ (top), intrinsic polarization fraction $\mathrm{m_{0}}$ (middle), and the ratio $b/(2\mathrm{RM}^2)$ (bottom), used as a diagnostic of Faraday depolarization. Contours and restoring beam size are the same as in \protect\cref{fig:rm}.} 
    \label{fig:bmbr}
\end{figure}

The RM distribution shown in \cref{fig:rm} reveals large intrinsic values confined to the innermost regions of the jet. Close to the VLBI core we measure $\mathrm{RM_{int}} \sim 10^{4}\,\mathrm{rad\,m^{-2}}$, which decreases systematically to $\sim 10^{3}\,\mathrm{rad\,m^{-2}}$ within the first $\sim 3$~mas downstream (see also \cref{fig:rm_pixel}). RM magnitudes of this order are typical for parsec-scale jets of radio-loud AGN observed at centimeter and millimeter wavelengths and are consistent with previous VLBI studies of 3C\,120 \citep[e.g.,][]{Gomez2011,Jorstad2007,Hovatta2012}.

The confinement of high RM values to the innermost jet strongly indicates that the dominant Faraday rotating medium is local to the AGN, rather than associated with the intergalactic medium or the Milky Way, whose contributions are expected to be at the level of only a few tens of $\mathrm{rad\,m^{-2}}$. The observed monotonic decline of RM with distance from the core is naturally explained by a decrease in electron density and/or magnetic-field strength as the jet expands, consistent with a stratified magneto-ionic environment closely associated with the jet. This contrasts with \citet{Gomez2011}, who argued that part of the Faraday rotation in 3C\,120 may originate in localized foreground clouds interacting with the jet. {A similarly complex Faraday environment has been reported in the radio galaxy 3C\,111 by \citet{bartolini2025}, who found enhanced RM values associated with a localized flat-spectrum region in the jet, potentially indicating an interaction with dense plasma from the surrounding clumpy torus. In contrast, the RM distribution in 3C\,120 exhibits a more systematic decrease with distance from the VLBI core, without a comparably distinct localized enhancement. This behavior is consistent with a gradual decrease in the density and/or magnetic-field strength of the Faraday-rotating plasma along the jet. Nevertheless, as demonstrated by \citet{bartolini2025}, localized interactions with the surrounding medium may contribute significantly to the observed Faraday rotation in radio galaxies and cannot be entirely excluded in 3C\,120.}

No statistically significant transverse RM gradients are detected across the jet. Given the narrow jet width and the limited transverse resolution at the available frequencies, this non-detection is likely dominated by beam convolution effects rather than the intrinsic absence of transverse RM structure. Consequently, the presence of ordered toroidal or helical magnetic-field components on unresolved scales cannot be excluded. 

\subsection{Longitudinal RM and depolarization behavior}

The systematic decrease in RM along the jet is accompanied by pronounced changes in depolarization. As seen in the top panel of \cref{fig:bmbr}, within the inner $\sim 1$~mas, the depolarization parameter reaches large negative values, with $b \sim -10^{8}\,\mathrm{m^{-4}}$, indicating strong wavelength-dependent depolarization. At larger distances, $b$ increases toward less negative values, reaching $b \sim -10^{5}\,\mathrm{m^{-4}}$ at $\sim 2.5$~mas from the core, suggesting that depolarization becomes progressively weaker downstream.

This behavior suggests that the magnetized plasma capable of producing significant Faraday dispersion is confined primarily to the innermost jet region. In this region, strong depolarization is likely caused by a combination of Faraday dispersion, synchrotron opacity, and unresolved substructure. As the jet propagates outward and becomes optically thin, the reduced depolarization is consistent with either a more uniform Faraday screen or a decreasing contribution from internal Faraday rotation. Similar longitudinal trends in RM and depolarization have been reported in other VLBI studies of AGN jets and are commonly interpreted as signatures of jet expansion and diminishing interaction with the surrounding medium \citep[e.g.,][]{Hovatta2012}.

We emphasize that the relatively narrow wavelength coverage at high radio frequencies limits the leverage on the $\lambda^{4}$ dependence of depolarization. The derived values of $b$ should therefore be regarded as qualitative indicators of relative depolarization strength rather than precise quantitative measurements.

\subsection{Constraints on the Faraday rotating medium}

The ratio $b/(2\mathrm{RM}^{2})$ provides a diagnostic for distinguishing between different Faraday depolarization scenarios \citep{Hovatta2012,Livingston2025}. Along the jet of 3C\,120, this ratio remains approximately uniform and close to zero (bottom panel of \cref{fig:bmbr}), with typical values of $\sim 0$, with some deviations of $\approx 0.2$. Such behavior is inconsistent with a purely external, turbulent Faraday screen characterized by large random RM fluctuations, with lower mean RM magnitudes.

Instead, the observed values are consistent with scenarios in which Faraday rotation occurs either internally within the synchrotron-emitting plasma or in a thin, unresolved sheath immediately surrounding the jet, with limited RM variance on scales smaller than the beam. Given the sensitivity of this ratio to uncertainties in both RM and $b$, and the limited frequency sampling, the present data do not allow an unambiguous distinction between internal Faraday rotation and a partially mixed external screen. Broader wavelength coverage and higher sensitivity observations will be required to place stronger constraints on the nature of the Faraday rotating medium.

\subsection{Core shift}
\label{sec:core_shift_B_field}
From the core shift analysis across five frequency bands, we obtained a power-law index of 
$k_r = 0.94 \pm 0.16$, consistent with expectations for a conical, synchrotron self-absorbed 
jet in approximate equipartition between particle and magnetic energy densities \citep{Lobanov1998}. 
This value is consistent with the theoretical prediction of $k_r \approx 1$, supporting the 
interpretation that the observed VLBI core at each frequency corresponds to the surface where 
the optical depth reaches unity.

We estimated the magnetic field strength at a distance of 1\,pc from the jet apex, $B_{\rm 1pc}$, 
using core shift measurements relative to the 86\,GHz core position. The calculation follows 
the framework outlined in \citet{Lobanov1998} and \citet{OSullivan2009}, in which the core 
shift measure $\Omega_{r\nu}$ is computed for each frequency pair and used to infer $B_{\rm 1pc}$,
assuming a conical jet geometry and synchrotron self-absorption. For 3C\,120, we adopted typical
jet parameters from the literature: a viewing angle $\theta = 9.7^\circ$, 
a Doppler factor $\delta = 5.9$ \citep{Hovatta2009}, a jet half-opening angle 
$\phi = 2^\circ$ \citep{Agudo2012,Pushkarev2017}, and a luminosity distance $D_L = 140$\,Mpc 
\cite{Gomez2011}.

The core shift measure $\Omega_{r\nu}$ (in pc$\cdot$GHz) for a given frequency pair 
$(\nu_1, \nu_2)$ is calculated following \citet{Lobanov1998} as:

\begin{equation}
\Omega_{r\nu} = 4.85 \times 10^{-9} \cdot \frac{\Delta r\cdot \, D_L}{(1 + z)^2} \cdot \frac{\nu_1^{1/k_r} \, \nu_2^{1/k_r}}{\nu_2^{1/k_r} - \nu_1^{1/k_r}},
\end{equation}

\noindent
where $\Delta r$ is the measured core shift in milliarcseconds (mas) between the two frequencies, $D_L$ is the luminosity distance in parsecs, $z$ is the redshift, and $k_r$ is the frequency dependence index. This expression assumes a stratified, self-similar jet in which the radio core marks the transition point where the optical depth $\tau \approx 1$.

The magnetic field at 1\,pc from the jet base is then computed using the expression derived by \citet{zdziar2015}, which builds upon the core shift model:

\begin{equation}
B_{\rm 1pc} \simeq 0.025 \cdot \frac{\Omega_{r\nu}^{3/4} \cdot (1 + z)^{3/4}}{\phi^{1/4} \, \delta^{1/2} \, \sin^{1/2} \theta},
\end{equation}

\noindent
where $\phi$ is the jet half-opening angle (in radians), $\delta$ is the Doppler factor, and $\theta$ is the jet viewing angle (in radians). This formulation assumes a conical, self-similar jet under approximate equipartition and synchrotron self-absorption, and incorporates geometric and relativistic effects relevant for VLBI core positions.

\begin{table}
    \centering
    \caption{Magnetic field strength at 1\,pc, estimated relative to the 86~GHz core.}\label{tab:B1}
    \begin{tabular}{cccccc}
        \hline\hline
        $\nu$ (GHz) & $\Delta r$ (mas) & $\Omega_{r\nu}$ (pc GHz) & $B_{\rm 1pc}$ (G) \\
        \hline
        43 & $0.099\pm0.014$ & 6.60 $\pm$ 0.93& 0.245 $\pm$ 0.026 \\
        24 & $0.261\pm0.034$ & 6.57 $\pm$ 0.86& 0.244 $\pm$ 0.023 \\
        15 & $0.342\pm0.040$ & 4.60 $\pm$ 0.54& 0.187 $\pm$ 0.016 \\
        12 & $0.404\pm0.043$ & 4.12 $\pm$ 0.55& 0.172 $\pm$ 0.014 \\
        \hline
    \end{tabular}
\end{table}

The resulting magnetic field strengths at 1\,pc from the core are $B_{\rm 1pc} \approx 0.17-0.25$\,G (see~\cref{tab:B1}), for the considered frequency pairs. To our knowledge, this is the first core-shift–based estimate of \(B_{\rm 1pc}\) for 3C\,120. These values are in agreement with previous estimates to other radio-loud AGN \citep{OSullivan2009,Pushkarev2012}, and support the assumption of near-equipartition conditions in the innermost jet regions.

\subsection{Magnetic field strength profile}
\label{sec:B_profile}

\begin{figure}
    \centering
    \includegraphics[width=1.0\linewidth, trim= 2 2 2 2,clip]{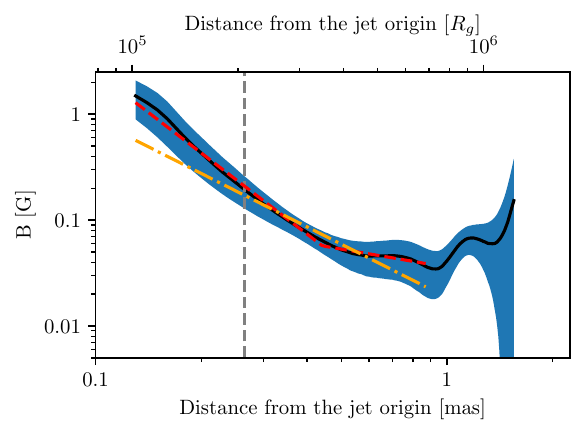}\put(-64,179){\colorbox{white}{[$R_S$]}}
    \caption{Magnetic field strength as a function of distance along the 3C\,120 jet, derived from the synchrotron turnover analysis. The black solid line shows the observed magnetic field measurements, with the blue shaded region indicating the associated uncertainties, estimated from error propagation. The orange dot-dashed line represents a single power-law fit of the form $ B \propto r^{m} $, yielding $ m = -1.7 \pm 0.2 $. The red dashed line shows a broken power-law fit with indices $ m_1 = -2.5 \pm 0.3 $ (inner region) and $ m_2 = -0.6 \pm 0.5 $ (outer region), and a break distance at $ r_{\textrm{break}} = 0.4 \pm 0.1 $\,mas. The vertical gray dashed line indicates the projected distance corresponding to 1\,pc.}
    \label{fig:B_profile}
\end{figure}

The magnetic field strength in each pixel was estimated following the approach of \citet{1998A&AS..132..261L}. For a synchrotron self-absorbed source, the magnetic field strength can be written as \citep{1991bja..book..187C,1991bja..book.....H}
\begin{equation}
    B(r) = C_{0}\, \nu_{m}^{5}\, S_{m}^{-2}\, R^{4},
\end{equation}
where $\nu_{m}$ is the synchrotron turnover frequency, $S_{m}$ is the turnover flux density, and $R$ is the characteristic size of the emitting region. The normalization constant is given by
\begin{equation}
    C_{0} = B_{\mathrm{core}}\, \nu_{\mathrm{m,core}}^{-5}\, S_{\mathrm{m,core}}^{2}\, R_{\mathrm{core}}^{-4},
\end{equation}
and is determined using the magnetic field strength in the VLBI core, $B_{\mathrm{core}}$, obtained from the core-shift analysis (\cref{sec:core_shift_B_field}).

Since our analysis is performed in the image domain, we convert the turnover flux density into turnover intensity. Using $S_{m} = I_{m} \Omega \propto I_{m} \theta^{2} \propto I_{m} R^{2}$, the expression for the magnetic field strength in each pixel becomes
\begin{equation}
    B_{i,j} = C_{0}\, (\nu_{m})^{5}_{i,j}\, (I_{m})^{-2}_{i,j},
\end{equation}
where $i,j$ denote the pixel indices and
\begin{equation}
    C_{0} = B_{\mathrm{core}}\, \nu_{\mathrm{m,core}}^{-5}\, I_{\mathrm{m,core}}^{2}.
\end{equation}
The resulting magnetic field strength profile along the jet is shown in \cref{fig:B_profile}.

The measured magnetic field strength profile, shown by the thick black curve in \cref{fig:B_profile}, exhibits an overall power-law decrease out to $\sim 1$\,mas from the VLBI core. Beyond this distance, the magnetic field strength increases again. This increase coincides with enhanced linear polarization in the same region (see middle panel of \cref{fig:bmbr}), suggesting that this feature is associated with a shock. Another notable feature of the profile is a break at a distance of $\sim 0.4$\,mas from the core, where the power-law slope appears to change. Given the relatively large uncertainties, indicated by the blue shaded region in \cref{fig:B_profile}, we tested the statistical significance of this apparent change in slope.

To this end, we fitted both a single power-law model and a broken power-law model to the data. Due to the assumed shock area and the induced increase in magnetic field strength, data with distance $>0.9$\,mas from the core were excluded from further analysis. The corresponding fits are shown in \cref{fig:B_profile} by the dash--dotted and dashed lines, respectively. We then evaluated the models using the Akaike information criterion \citep[$AIC$;][]{akaike1974} and the Bayesian information criterion \citep[$BIC$;][]{schwarz1978}. We obtain $AIC_{\mathrm{single}} \approx 13$ and $AIC_{\mathrm{broken}} \approx 9$, indicating that the broken power law provides a better description of the data. For the Bayesian criterion, we find $BIC_{\mathrm{single}} \approx 18$ and $BIC_{\mathrm{broken}} \approx 18$, implying no clear preference between the two models. With $\Delta AIC \approx 4$, the broken power-law model is moderately favored, while the $BIC$ suggests that the evidence is not decisive. Additional observations, particularly at higher frequencies, are required to confirm the presence of this break; this will be addressed in future work.

Although the $AIC$ moderately favors a broken power-law description, the $BIC$ doe not indicate a clear preference between the two models. Therefore, the apparent change in slope should be interpreted with caution. If the brokent power-law is adopted, 
the inferred break may be consistent with the model predictions for AGN jets \citep{1979ApJ...232...34B, 1984RvMP...56..255B, 2009ApJ...698.1570L, 2020MNRAS.495.3576K}. As shown in \cref{fig:B_profile}, in the downstream region near the assumed shock, the magnetic field declines as $B \propto r^{m}$ with $m=-0.6\pm0.5$. Within uncertainties, this is consistent with the value $m=-1$ expected for a predominantly toroidal magnetic field geometry. Upstream of the break, the profile steepens to $m=-2.5\pm0.3$. This decline is significantly steeper than expected for simple toroidal ($m=-1$) or poloidal ($m=-2$) magnetic-field configurations, suggesting that the measured slope likely reflects local conditions in the inner jet rather than the global magnetic-field structure.

If this steep profile were extrapolated toward the jet apex down to the Schwarzschild radius ($R_{\rm S}$), the implied magnetic field strength would reach values of order $10^{12}$\,G. Such values are far larger than the $10^{3}$--$10^{5}$\,G typically inferred near the event horizons of supermassive black holes. For comparison, extrapolating the single power-law model with $m=-1.7$ gives a magnetic field strength of approximately $10^{8}$\,G. These could 
indicate that the steep inner slope cannot represent the global magnetic-field scaling of the jet. Instead, the upstream region likely traces a localized structure, such as a compression or recollimation features associated with the observed polarization enhancement {\citep{2018ApJ...862..151H}}. 

Probing the region upstream of the inferred break requires observations that access smaller physical scales closer to the jet base. Higher-frequency VLBI observations provide both improved angular resolution and reduced synchrotron opacity, allowing the jet to be traced to regions progressively nearer to the central engine. Such observations will be essential to determine where the magnetic-field profile transitions from the steep decline observed here to the flatter scaling expected for a toroidally dominated jet. In particular, millimeter-VLBI observations may directly constrain the location of this transition, providing stronger tests of jet collimation and magnetic-field evolution models.

\section{Summary and conclusions}

We have presented quasi-simultaneous, multi-frequency polarimetric VLBI observations of the radio-loud AGN \ttar spanning $12-86$\,GHz, combining a VLBA+EF experiment at 12, 15, 24, and 43\,GHz with a GMVA observation at 86\,GHz obtained one week later. By leveraging the high angular resolution and broad frequency coverage, we traced the inner-jet emission and polarization on sub-milliarcsecond scales, and we connected opacity effects, Faraday rotation, and synchrotron spectral properties to the underlying magnetic-field configuration.

The robust alignment of the multi-frequency images using optically thin jet features enables accurate measurements of frequency-dependent core positions. Spectral index maps between adjacent frequency pairs further confirmed the opacity gradient along the jet and helped identify optically thin regions suitable for image alignment and core-shift analysis. The resulting core-shift relation follows a power law $r_{\rm core}\propto \nu^{-1/k_r}$ with $k_r = 0.94 \pm 0.16$, consistent with a conical, synchrotron self-absorbed jet close to equipartition. Using this core-shift framework and literature constraints on the jet geometry and Doppler boosting, we inferred a magnetic field strength at 1\,pc from the jet apex of order $B_{\rm 1pc} \simeq 0.17-0.25$\,G. These values are broadly consistent with core-shift–based magnetic-field estimates in other radio-loud AGN.

We complemented the core-shift analysis with a spatially resolved synchrotron turnover study by fitting a homogeneous SSA spectrum to the five-frequency data, enforcing common resolution, matched $uv$-coverage, and core-shift corrections. From the derived longitudinal profiles of turnover frequency and turnover intensity, we obtained an effective magnetic-field strength profile along the jet. The magnetic field decreases with increasing distance from the core, and the profile is consistent with a change in slope at $\sim 0.4$\,mas, although current uncertainties do not allow a decisive model selection. If confirmed with additional high-frequency coverage and improved transverse resolution, such a break would be naturally interpreted as a transition in the dominant magnetic-field geometry and/or jet collimation regime, with the downstream behavior consistent with a predominantly toroidal component. The steeper upstream decline ($m \approx -2.5$) is significantly steeper than expected for simple toroidal ($m=-1$) or poloidal ($m=-2$) configurations, and therefore likely reflects localized conditions in the inner jet rather than a global change in magnetic-field geometry.

This interpretation is further supported by the fact that the steep upstream decline does not reflect the jet global magnetic-field scaling. If the inner slope of $m \approx -2.5$ were extrapolated toward the jet apex down to scales comparable to $1\,R_{\rm S}$, the implied magnetic field strength would reach values exceeding by several orders of magnitude the $\sim10^{3}-10^{5}$\,G typically inferred for accreting supermassive black holes. This indicates that the steep inner profile likely reflects local conditions in the jet, such as compression or recollimation, rather than the large-scale magnetic-field structure. In contrast, the downstream slope is consistent, within uncertainties, with the canonical $B \propto r^{-1}$ scaling expected for a predominantly toroidal magnetic field. This suggests that the magnetic-field profile must flatten somewhere upstream of the region probed in the present observations. Higher-frequency VLBI observations will be essential for tracing the jet closer to the central engine and determining where this transition occurs, thereby providing stronger constraints on the magnetic-field structure and jet collimation near the launching region.

{Finally, while the wide frequency range from 12 to 86~GHz enables us to probe the Faraday rotation and depolarization properties of the inner jet of 3C~120, the limited number of polarization detections and the narrow coverage in $\lambda^2$ restrict our sensitivity to complex Faraday structures and multiple RM components. Future multi-epoch, multi-frequency VLBI observations with improved sensitivity and more densely sampled wavelength coverage will be essential to fully disentangle internal and external Faraday rotation processes and to resolve transverse RM structures across and along the jet.}

\section*{Data Availability}
The maps of $\mathrm{RM_{obs}}$ and $\mathrm{EVPA_0}$ shown in \cref{fig:rm} and associated uncertainties are only available in electronic form at the CDS via anonymous ftp to \href{http://cdsarc.u-strasbg.fr/}{cdsarc.u-strasbg.fr} (130.79.128.5) or via \href{http://cdsweb.u-strasbg.fr/cgi-bin/qcat?J/A+A/}{http://cdsweb.u-strasbg.fr/cgi-bin/qcat?J/A+A/}.

\begin{acknowledgements}
    M2FINDERS project has received funding from the European Research Council (ERC) under the European Union’s Horizon 2020 research and innovation programme (grant agreement No 101018682). 
    We thank Y. Kovalev for the discussion and constructive criticism during the preparation of this paper. 
    We also thank N. Kosogorov for early efforts on EVPA measurements related to this project. 
    MML acknowledges support of the Agencia Nacional de Investigación y Desarrollo (ANID) through FONDECYT Iniciaci\'{o}n grant no.~11251078.
    PB is supported by the ERC grant No. 101076060.
    MW is supported by a~Ramón y Cajal grant RYC2023-042988-I from the Spanish Ministry of Science and Innovation, and he also acknowledges financial support from the Severo Ochoa grant CEX2021-001131-S funded by MCIN/AEI/ 10.13039/501100011033.
    IA acknowledges financial support from grant CEX2021-001131-S funded by MCIN/AEI/10.13039/501100011033 to the Instituto de Astrof\'isica de Andaluc\'ia-CSIC". Acquisition and reduction of the POLAMI data was supported in part by MICIN through grants PID2019-107847RB-C44 and PID2022-139117NB-C44
    The VLBA is an instrument of the National Radio Astronomy Observatory. The National Radio Astronomy Observatory is a facility of the National Science Foundation operated by Associated Universities, Inc. 
    This work is based on observations with the 100-m telescope of the MPIfR (Max-Planck-Institut für Radioastronomie) at Effelsberg. 
    This research has used data obtained with the Global Millimeter VLBI Array (GMVA), which consists of telescopes operated by MPIfR, IRAM, Onsala, Metsahovi, Yebes, the Korean VLBI Network, the Greenland Telescope, the Green Bank Observatory, and the VLBA. GMVA data are correlated at the MPIfR correlator in Bonn, Germany. 
    We acknowledge the entire GMVA team, the various observatories, and the correlator for making this research possible.
    The POLAMI observations were carried out at the IRAM 30m Telescope. IRAM is supported by INSU/CNRS (France), MPG (Germany), and IGN (Spain).
    This work used the Swinburne University of Technology software correlator \citep{Deller2011}, developed as part of the Australian Major National Research Facilities Programme and operated under licence. 
\end{acknowledgements}

\bibliographystyle{aa_url}
\bibliography{aanda} 

\end{document}